\documentclass[11pt,a4paper]{article}

\usepackage[T1]{fontenc}
\usepackage{mathptmx}
\usepackage[a4paper,left=2.5cm,right=2.5cm,top=2.5cm,bottom=2.5cm]{geometry}
\usepackage{graphicx}
\usepackage{amsmath,amssymb}
\usepackage{bm}
\newcommand{\hbarx}{{\mathchar'26\mkern-9mu h}}
\usepackage{microtype}
\usepackage{booktabs,array}
\usepackage[font=small,labelfont=bf,labelsep=period]{caption}
\usepackage[numbers,sort&compress]{natbib}
\usepackage[colorlinks=true,linkcolor=blue,citecolor=blue,urlcolor=blue]{hyperref}
\usepackage{setspace}
\graphicspath{{./}{figures/}}
\newcommand{\eps}{\varepsilon}
\newcommand{\epsperp}{\varepsilon_\perp}
\newcommand{\meV}{\ensuremath{\,\mathrm{meV}}}
\newcommand{\nm}{\ensuremath{\,\mathrm{nm}}}

\makeatletter
\g@addto@macro\appendix{%
  \setcounter{table}{0}}
\makeatother

\begin{document}

\begin{flushleft}
{\LARGE\bfseries Electrostatic limits of label-free optical biosensing with interlayer excitons in van der Waals heterobilayers\par}
\vspace{12pt}
{\large Moses O. Alhassan$^{1,*}$, Raimi Nurudeen$^{1}$ and Ilemona S. Omeje$^{1,*}$\par}
\vspace{8pt}
{\small $^{1}$\,Surface Optimization Research \& Consulting (SOREC) LLC, Hattiesburg, Mississippi, USA\par
\vspace{4pt}
$^{*}$\,Authors to whom any correspondence should be addressed.\par
E-mail: \href{mailto:moses.a@soreclabs.com}{moses.a@soreclabs.com} and \href{mailto:ilemona.o@soreclabs.com}{ilemona.o@soreclabs.com}\par}
\end{flushleft}

\vspace{10pt}
\noindent\textbf{Abstract}\par\smallskip
\noindent Interlayer excitons in transition-metal dichalcogenide heterobilayers carry a permanent out-of-plane dipole, which makes their emission energy sensitive to electric fields. In principle, this sensitivity allows label-free optical biosensing, in which analyte binding is read as a shift of the photoluminescence (PL) peak. Here we quantify how large such shifts can be. We combine a Wannier-exciton model in a finite-thickness multilayer dielectric with Poisson--Boltzmann electrostatics of the sensing interface, and benchmark it against published measurements of exciton binding energies, interlayer 1s--2p transitions, environment-induced PL shifts, and the Stark slope and single-electron response of moir\'e-trapped excitons. Two transduction routes are considered, namely a Stark shift from bound charge and dielectric screening by the analyte layer. In physiological buffer, a bound charge of $10^{12}\,e/\mathrm{cm}^2$ shifts the PL peak by only 0.03--0.05\meV, because counter-ions screen the field; without a back gate the shift vanishes. Dielectric changes behind a 1\nm\ linker give less than 1\meV, because band-gap and binding-energy changes nearly cancel. Measurable ensemble signals (11--16\meV) require dry readout with a gated device. In contrast, a single moir\'e-trapped exciton under 1--2\nm\ of hBN shifts by 7--16\meV\ per elementary charge bound above it, well above the predicted spectral jitter, which enables single-molecule detection at cryogenic temperature. We derive design rules, including a signal-to-jitter ratio $1/\sqrt{n_f A_\mathrm{eff}}$, that map where interlayer-exciton sensing can and cannot work.


\bigskip
\section{Introduction}

Stacking two different monolayer transition-metal dichalcogenides (TMDs) into a van der Waals heterostructure~\cite{geim2013} with type-II band alignment produces interlayer excitons, in which the electron and the hole reside in different layers about 0.6\nm\ apart~\cite{rivera2015,rivera2018,jauregui2019,joe2024}. The resulting permanent out-of-plane dipole gives a linear Stark effect, and dual-gated devices tune the emission energy by tens of meV~\cite{jauregui2019,ciarrocchi2019,baek2020}. A small twist angle adds a moir\'e potential that traps single interlayer excitons~\cite{yu2017,tran2019,jin2019,seyler2019}, which then emit narrow lines with widths near 0.1\meV\ at cryogenic temperature~\cite{baek2020}. Excitons in atomically thin semiconductors are also sensitive to their dielectric surroundings, because the Coulomb interaction is only weakly screened and extends outside the layer~\cite{chernikov2014,ugeda2014,raja2017}.

Both properties make interlayer excitons attractive for label-free optical biosensing. Label-free optical sensors detect biomolecules and whole cells through the refractive-index change that their binding produces, for example at the tip of an optical fiber~\cite{nurlankyzy2026}. Monolayer TMDs are already used as channels of label-free field-effect biosensors~\cite{sarkar2014,lee2014,kalantarzadeh2016}, and the dielectric sensitivity of excitons has been used as an optical probe of charge order in an adjacent moir\'e layer~\cite{xu2020}. In such a sensor, an analyte binds to a receptor layer on the heterobilayer, changes the local electrostatic or dielectric environment, and shifts the interlayer-exciton photoluminescence (PL) peak. The readout is purely optical, so the sensing area needs no electrical contacts. Two transduction routes are possible. In the \emph{charge route}, the net charge of the bound analyte creates an out-of-plane field and hence a Stark shift. In the \emph{dielectric route}, the analyte layer replaces water next to the TMD and changes the screening of the Coulomb interaction, which shifts both the quasiparticle band gap and the exciton binding energy.

How large these shifts are under realistic conditions has not been established. Field-effect-transistor (FET) biosensors have shown that mobile ions in physiological solutions screen the field of a bound charge within a Debye length of about 1\nm~\cite{stern2007,kesler2020}. Strategies to extend the sensing range include biomolecule-permeable polymer layers~\cite{gao2015,gao2016} and receptors that change conformation close to the channel~\cite{nakatsuka2018}. An optical readout adds two questions that do not arise for FETs. For the charge route, only the part of the surface potential that drops across the 0.6\nm\ between the two layers produces a Stark shift, and this fraction depends on the gate and on the ionic strength. For the dielectric route, a change of the outer dielectric lowers the band gap and the binding energy by similar amounts, so the PL shift is a small difference of two large terms~\cite{raja2017,cho2018}. To our knowledge, neither effect has been quantified for interlayer excitons in a sensing geometry.

The aim of this work is to determine whether these shifts can be resolved under realistic sensing conditions, and to identify the device parameters that control them. To this end, we compute the PL response of an interlayer-exciton sensor from the exciton physics through to the electrolyte. We combine a Wannier-exciton model in a finite-thickness multilayer dielectric with Poisson--Boltzmann electrostatics of the sensing interface, and we test the model against nine published measurements before using it for predictions. These include exciton binding energies, environment-induced PL shifts, the Stark slope of moir\'e-trapped excitons, and the shift of a trapped exciton caused by a single electron. We then evaluate both transduction routes for uniform and discrete bound charges as functions of ionic strength, receptor thickness and gate geometry, and we extend the analysis to single moir\'e-trapped excitons.

The paper is organized as follows. Section~\ref{sec:model} describes the exciton model, the band-gap renormalization and the electrostatics of the sensing interface. Section~\ref{sec:validation} compares the model with published measurements. Section~\ref{sec:ensemble} examines ensemble readout through the charge and dielectric routes, including the effect of discrete bound charges. Section~\ref{sec:single} considers single moir\'e-trapped excitons as probes of individual bound molecules. Section~\ref{sec:discussion} discusses the sensing regimes and the limitations of the model, and Sec.~\ref{sec:conclusion} concludes.

\section{Model}
\label{sec:model}

\begin{figure}[t]
\centering
\includegraphics[width=8.69cm]{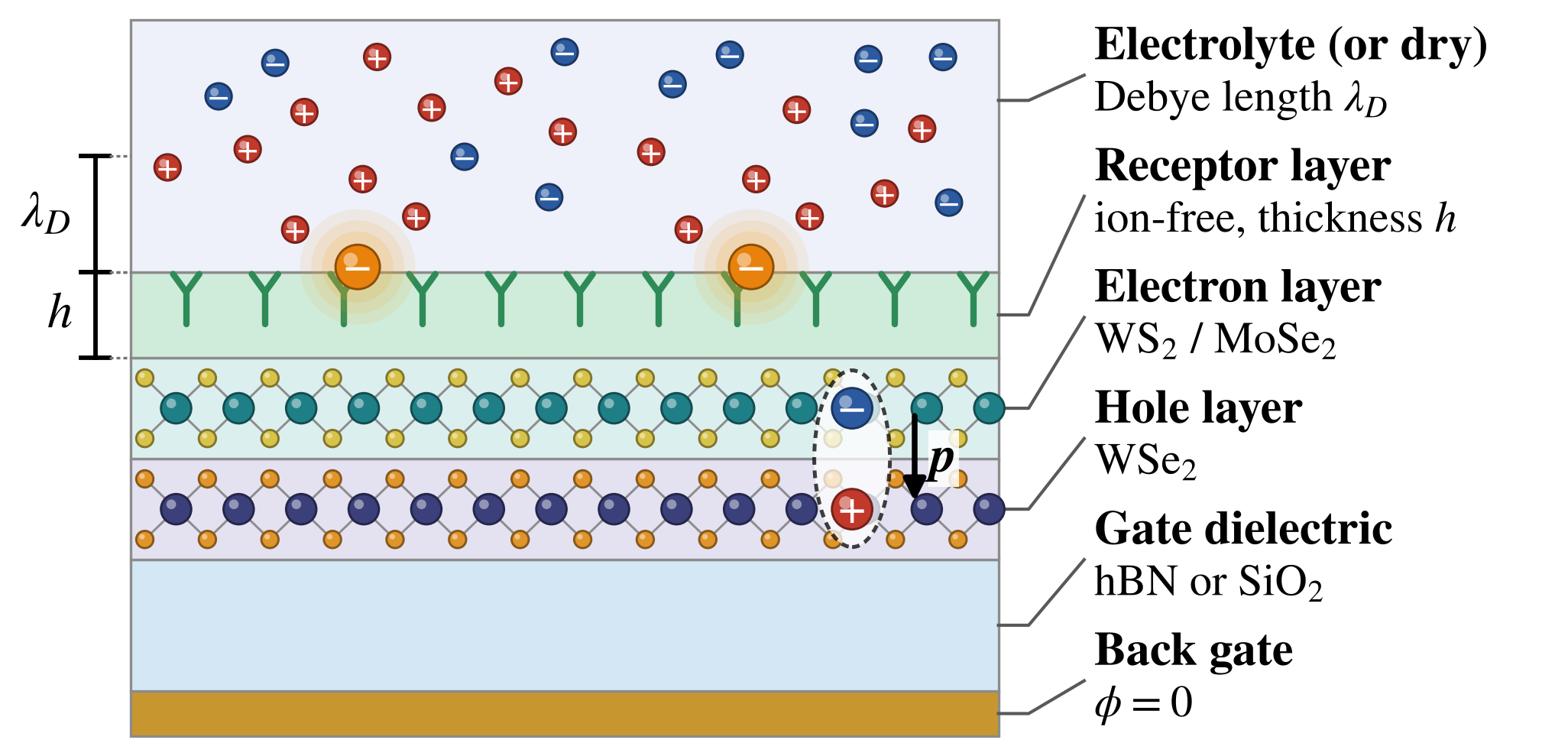}
\caption{Sensor geometry (not to scale). A heterobilayer on a gate dielectric with a back gate at potential $\phi=0$ is covered by an ion-free receptor layer of thickness $h$. Bound analyte charges (orange) sit at the receptor surface, and mobile ions in the electrolyte screen them within the Debye length $\lambda_D$. For dry readout the electrolyte is replaced by air. The interlayer exciton has its electron in the upper layer and its hole in the lower layer, so its dipole $\bm p$ points downward, and it senses the potential difference between the two layers. For the single-emitter regime (Sec.~\ref{sec:single}) a thin hBN layer separates the receptor from the electron layer.}
\label{fig:schematic}
\end{figure}

\subsection{Excitons in a layered dielectric}

We treat the exciton as a Wannier pair with relative coordinate $\bm r$ in the plane. Each TMD layer is a slab of thickness $t$ (half the bulk $c$ lattice constant) with in-plane permittivity $\eps_\parallel = 4\pi\chi_{2D}/t$, where $\chi_{2D}$ is the first-principles 2D polarizability~\cite{berkelbach2013}. This finite-thickness (Rytova) model~\cite{rytova1967} reduces to the Keldysh form~\cite{keldysh1979} for $t\to 0$. For each in-plane wavevector $q$ we solve Poisson's equation exactly across the whole stack (TMD slabs, encapsulation, substrate, gate) by a transfer-matrix method, with carriers at the slab mid-planes. This gives a dimensionless screening function $F_{ij}(q)$ for a charge in layer $i$ seen in layer $j$, so that the screened interaction is $W_{ij}(q) = 2\pi e^2 F_{ij}(q)/q$. The exciton satisfies
\begin{equation}
\left[-\frac{\hbarx^2}{2\mu}\nabla^2 - e^2\!\int_0^\infty\! dq\, F_{eh}(q)\, J_0(qr)\right]\varphi(\bm r) = E\,\varphi(\bm r),
\label{eq:exciton}
\end{equation}
with reduced mass $\mu$. For intralayer excitons we use measured reduced masses~\cite{goryca2019}; for interlayer excitons we combine the DFT electron and hole masses of the two layers~\cite{kormanyos2015}. Equation~(\ref{eq:exciton}) is solved for angular momentum $m=0$ and $m=1$ by two independent methods, a finite-volume radial grid and an even-tempered Gaussian basis with matrix elements evaluated in $q$ space. Material parameters are listed in Table~\ref{tab:params}.

\begin{table}[b]
\caption{Material parameters. $\chi_{2D}$ from Ref.~\cite{berkelbach2013}; carrier masses from Ref.~\cite{kormanyos2015}; measured reduced masses $\mu$ from Ref.~\cite{goryca2019}. Masses in units of the free-electron mass.}
\label{tab:params}
\begin{tabular}{lccccc}
\toprule
 & $\chi_{2D}$ (nm) & $t$ (nm) & $m_e$ & $m_h$ & $\mu$ \\
\midrule
MoS$_2$  & 0.660 & 0.615 & 0.43 & 0.54 & 0.275 \\
MoSe$_2$ & 0.823 & 0.646 & 0.49 & 0.59 & 0.350 \\
WS$_2$   & 0.603 & 0.616 & 0.35 & 0.35 & 0.175 \\
WSe$_2$  & 0.718 & 0.648 & 0.39 & 0.36 & 0.20 \\
\bottomrule
\end{tabular}
\end{table}

\subsection{Band-gap renormalization}

A change of environment also shifts the quasiparticle gap. We evaluate the static image-charge (Coulomb-hole) self-energy of each carrier~\cite{cho2018},
\begin{equation}
\Delta\Sigma_i = \eta\,\frac{e^2}{2}\int_0^\infty dq\,\left[F^{\mathrm{env}}_{ii}(q) - F^{\mathrm{ref}}_{ii}(q)\right],
\label{eq:selfenergy}
\end{equation}
relative to a free-standing reference, and take the gap shift as $\Delta E_g = \Delta\Sigma_e + \Delta\Sigma_h$. The PL shift is $\Delta E_X = \Delta E_g - \Delta E_b$, where $E_b$ is the binding energy. With $\eta = 1$ the static model overestimates measured gap shifts by about 20\% (Sec.~\ref{sec:validation}). We therefore introduce one scale factor, $\eta = 0.79$, fitted to a single measurement and tested on three others. Dielectric-route results are reported for both $\eta=1$ and $\eta=0.79$.

\subsection{Sensor electrostatics}

The sensing interface (Fig.~\ref{fig:schematic}) is a one-dimensional stack consisting of a metal gate (potential $\phi = 0$), a gate dielectric (hBN static permittivities from Ref.~\cite{laturia2018}), the hole layer, the electron layer, an ion-free receptor layer of thickness $h$ and permittivity 3, and an electrolyte half-space. The TMD slabs have out-of-plane permittivity $\epsperp$; its value is fixed by experiment in Sec.~\ref{sec:validation}. Bound analyte charge is a sheet of density $\sigma$ at the receptor surface. In the electrolyte we solve the linearized Poisson--Boltzmann (Debye--H\"uckel) equation, $\nabla\cdot(\eps\nabla\phi) = \eps\kappa^2\phi$, with $\kappa = 1/\lambda_D$ and $\lambda_D = 0.304/\sqrt{I}\nm$ for ionic strength $I$ in mol/L. Water has static permittivity 78.4 for these fields and optical permittivity 1.78 for exciton screening. The interlayer-exciton shift is
\begin{equation}
\Delta E_X = e\left[\phi(z_h) - \phi(z_e)\right],
\end{equation}
where $z_e$ and $z_h$ are the mid-planes of the electron and hole layers.

\subsection{Discrete charges}

Real analytes are discrete. For a point charge $Q$ at the receptor surface we solve the same layered problem for each in-plane wavevector, including ionic screening in the electrolyte, where a Fourier mode decays with $k = (q^2\eps_\parallel/\eps_\perp + \kappa^2)^{1/2}$. This gives a kernel $K(q) = Qe^2[G(q;z_h) - G(q;z_e)]$, the 2D Fourier transform of the energy shift of an exciton beneath the charge. We describe the exciton's centre of mass by a Gaussian of extent $l$, with form factor $w(q) = \exp(-q^2l^2/4)$. For molecules placed at random with density $n$, Campbell's theorem gives the mean shift and the inhomogeneous broadening,
\begin{align}
\langle \Delta E\rangle &= n\,K(0), \label{eq:mean}\\
\sigma_E^2 &= n\int\!\frac{d^2q}{(2\pi)^2}\,\left|K(q)w(q)\right|^2. \label{eq:var}
\end{align}
The shift of one exciton from a single charge at lateral offset $s$ is
\begin{equation}
f(s) = \int\!\frac{d^2q}{(2\pi)^2}\,K(q)\,w(q)\,J_0(qs).
\label{eq:single}
\end{equation}

\subsection{Numerical implementation}

All calculations were carried out with purpose-written Python code based on NumPy and SciPy. The exciton problem, Eq.~(\ref{eq:exciton}), is solved on a finite-volume radial grid and, independently, in an even-tempered Gaussian basis, and the two solvers agree to 0.001\meV. The transfer-matrix electrostatics, the Debye--H\"uckel solution of the electrolyte and the discrete-charge kernel of Eqs.~(\ref{eq:mean})--(\ref{eq:single}) are evaluated on logarithmic wavevector grids, and every quantity is checked against an analytic limit (Appendix~\ref{app:checks}).

\section{Validation against published measurements}
\label{sec:validation}

\begin{figure}[t]
\centering
\includegraphics[width=14.77cm]{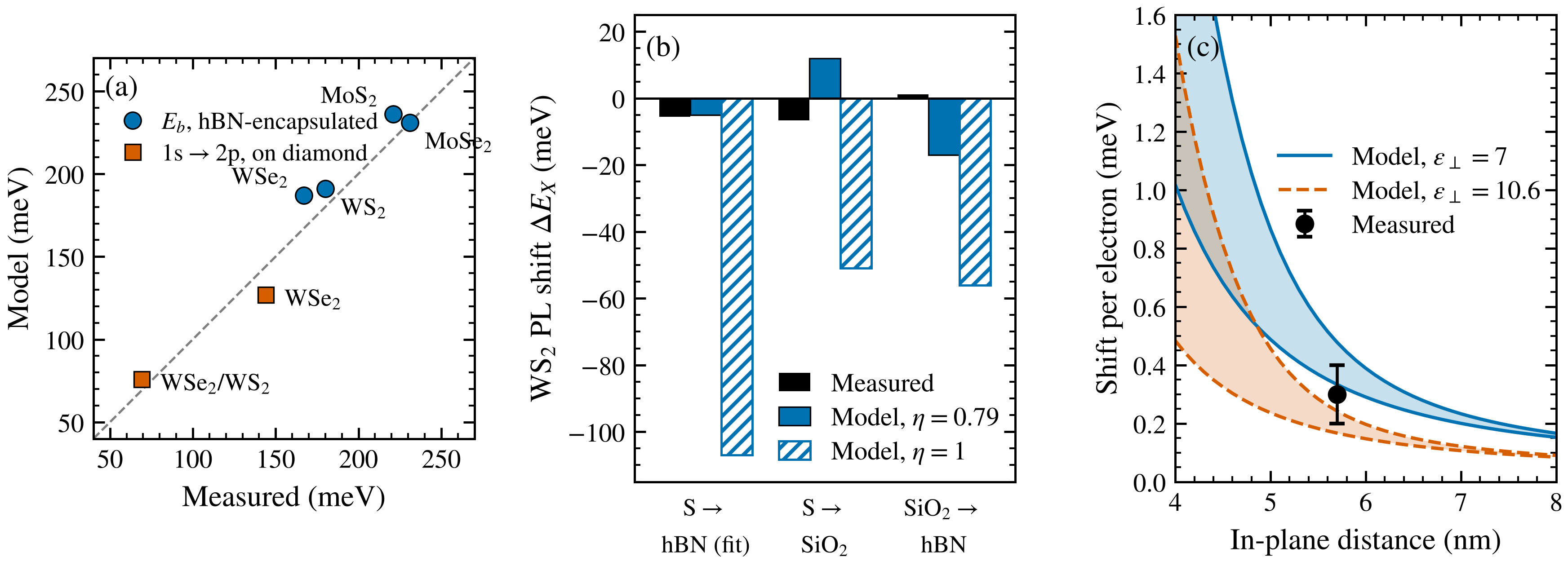}
\caption{Validation against published measurements. (a)~Model versus measured energies, namely binding energies of four monolayers encapsulated in hBN~\cite{goryca2019} (circles) and 1s$\to$2p transition energies of a WSe$_2$ monolayer and of the WSe$_2$/WS$_2$ interlayer exciton on diamond~\cite{merkl2019} (squares). The dashed line marks perfect agreement. (b)~PL shifts of WS$_2$ between suspended (S), SiO$_2$-supported and hBN-encapsulated environments measured in one study~\cite{cao2025}, compared with the raw ($\eta=1$, hatched) and calibrated ($\eta=0.79$) gap models. The factor $\eta$ is fitted to the first comparison only. (c)~Shift of a moir\'e-trapped exciton caused by one electron in a neighbouring moir\'e site. The measured value~\cite{baek2021} is compared with the model for $\epsperp=7$ (solid) and 10.6 (dashed); each band spans trap extents $l=1$ to 2\nm.}
\label{fig:validation}
\end{figure}

\begin{table}[t]
\caption{Benchmarks against published measurements. ``Raw'' uses $\eta = 1$ in Eq.~(\ref{eq:selfenergy}); ``calibrated'' uses $\eta = 0.79$.}
\label{tab:benchmarks}
\begin{tabular}{@{}>{\raggedright\arraybackslash}p{0.43\textwidth}>{\raggedright\arraybackslash}p{0.21\textwidth}>{\raggedright\arraybackslash}p{0.3\textwidth}@{}}
\toprule
Benchmark & Measured & Model \\
\midrule
Binding energies in hBN (MoS$_2$, MoSe$_2$, WS$_2$, WSe$_2$)~\cite{goryca2019} & 221, 231, 180, 167\meV & 236, 231, 191, 187\meV\ (mean error 12\meV) \\
Interlayer 1s--2p, WSe$_2$/WS$_2$ on diamond~\cite{merkl2019} & $69\pm5\meV$ & 76\meV \\
WSe$_2$ 1s--2p, hBN on diamond~\cite{merkl2019} & $144\pm6\meV$ & 127\meV \\
WS$_2$ PL shift, suspended $\to$ hBN (fit point)~\cite{cao2025} & $-5.5\meV$ & $-107$ raw, $-5$ calibrated \\
WS$_2$ PL shift, suspended $\to$ SiO$_2$~\cite{cao2025} & $-6.7\meV$ & $-51$ raw, $+12$ calibrated \\
WS$_2$ PL shift, SiO$_2$ $\to$ hBN~\cite{cao2025} & $+1.2\meV$ & $-56$ raw, $-17$ calibrated \\
WS$_2$ gap shift, silica $\to$ hBN~\cite{raja2017,goryca2019} & about $-162\meV$ & $-186$ raw, $-147$ calibrated \\
Trapped-exciton Stark slope, MoSe$_2$/WSe$_2$~\cite{baek2020} & 6.36\meV/V & 9.58\meV/V at $\epsperp=7$; matched at $\epsperp = 10.6$ \\
Shift from one electron 5.7\nm\ away~\cite{baek2021} & $+0.2$ to $+0.4\meV$ & $+0.14$ to $+0.66\meV$ \\
\bottomrule
\end{tabular}
\end{table}

Before using the model for predictions we checked it numerically and against experiment. Numerically, all of the checks summarized in Appendix~\ref{app:checks} pass. They include exact 2D hydrogen, the analytic image-charge series for a slab, the Keldysh limit of thin slabs, agreement of the two eigen-solvers to 0.001\meV, exact capacitor and Debye--H\"uckel solutions, and Parseval's identity for the single-charge kernel. Monolayer binding energies agree with diffusion Monte Carlo~\cite{mayers2015} to within 5\meV.

Figure~\ref{fig:validation} and Table~\ref{tab:benchmarks} compare the model with experiment. Binding energies in hBN agree with magneto-optical measurements~\cite{goryca2019} with a mean error of 12\meV, against 21\meV\ for the zero-thickness Keldysh model. The 1s--2p transition of the WSe$_2$/WS$_2$ interlayer exciton~\cite{merkl2019}, a pure test of the interlayer interaction, is reproduced within about 1.5 standard errors.

Environment-induced PL shifts are a stricter test, because $\Delta E_X$ is a small difference of two large terms. In one study that compares suspended, SiO$_2$-supported and hBN-encapsulated WS$_2$~\cite{cao2025}, the measured shifts are below 7\meV, whereas the raw static model predicts up to $-107\meV$. The raw model overestimates the gap change by about 20\%; neither the slab thickness nor dielectric anisotropy removes this without spoiling the binding energies. We therefore fit $\eta$ to the suspended $\to$ hBN comparison and test it on the other two and on the silica $\to$ hBN gap shift from independent studies~\cite{raja2017,goryca2019}. The held-out PL-shift errors are 18\meV, and the gap shift agrees to 15\meV. A static model cannot capture dynamical screening, which tends to stabilize the exciton energy against environmental changes~\cite{steinhoff2018}, so we treat $\eta$ as an empirical correction and report dielectric-route results for both $\eta = 1$ and $\eta = 0.79$.

The largest uncertainty for the charge route is $\epsperp$ of the TMD layers, which sets the fraction of an applied field that reaches the exciton. We fix it with the Stark slope of single moir\'e-trapped excitons in a dual-gated MoSe$_2$/WSe$_2$ device with 35.6\nm\ of hBN~\cite{baek2020}. Treating the stack as series capacitors, the slope is
\begin{equation}
\frac{dE_X}{dV} = \frac{d/\epsperp}{t_{\mathrm{hBN}}/\eps_{\mathrm{hBN}} + t_{\mathrm{TMD}}/\epsperp},
\end{equation}
with $d = 0.647\nm$ between the mid-planes. The measured 6.36\meV/V requires $\epsperp = 10.6$; the value 7 often assumed gives 9.58\meV/V. A shorter electron--hole separation at the trap sites, which the authors of Ref.~\cite{baek2020} discuss, would have a similar effect. We report charge-route results for $\epsperp = 7$ to 10.6.

Finally, a single electron added to a neighbouring moir\'e site 5.7\nm\ from a trapped emitter shifts it by $+0.2$ to $+0.4\meV$~\cite{baek2021}. Our single-charge kernel, Eq.~(\ref{eq:single}), gives $+0.14$ to $+0.66\meV$ over the parameter ranges, with the correct sign [Fig.~\ref{fig:validation}(c)]. This directly tests the quantity used for single-molecule predictions in Sec.~\ref{sec:single}.

\section{Limits of ensemble PL-shift sensing}
\label{sec:ensemble}

\subsection{Charge route}

\begin{figure}[t]
\centering
\includegraphics[width=14.83cm]{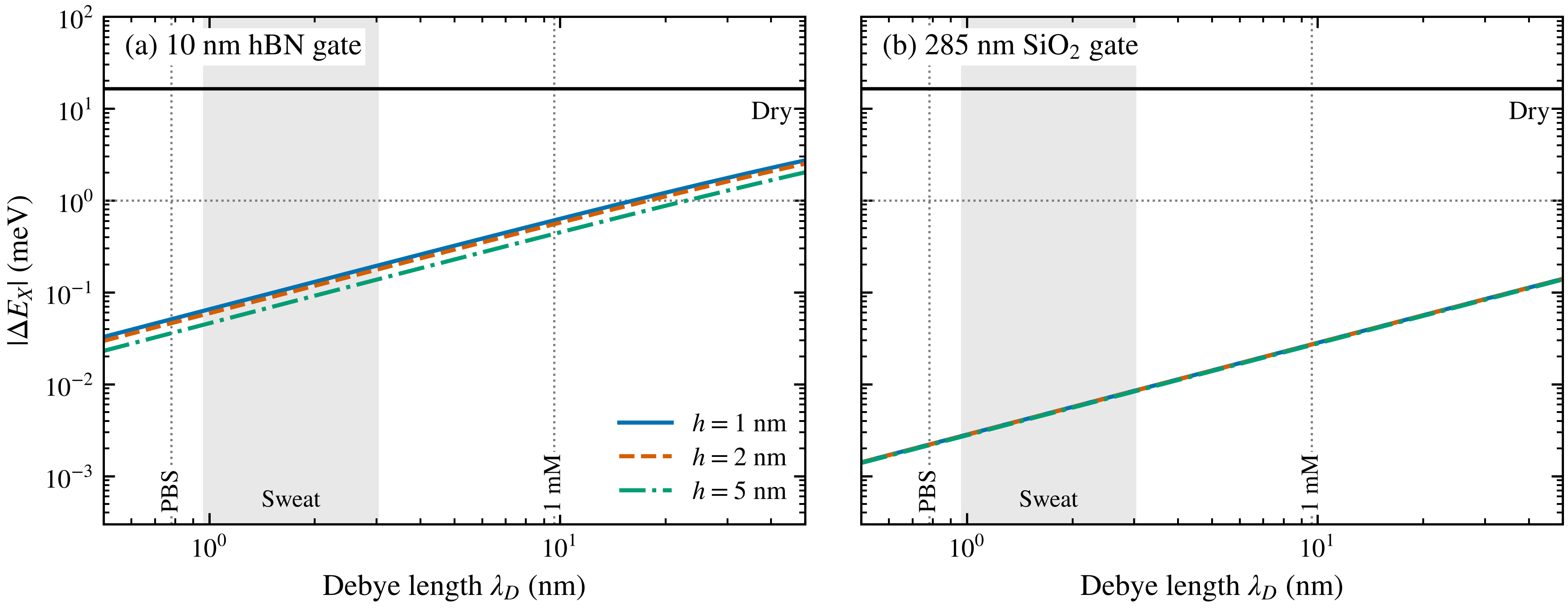}
\caption{Charge route. Magnitude of the interlayer-exciton PL shift of a WSe$_2$/WS$_2$ device for a bound charge of $10^{12}\,e/\mathrm{cm}^2$ as a function of the Debye length of the electrolyte, for receptor heights $h=1$, 2 and 5\nm, with (a)~a 10\nm\ hBN gate and (b)~a 285\nm\ SiO$_2$ gate. The solid horizontal line is the dry value and the dotted horizontal line marks 1\meV. Vertical dotted lines mark PBS and a 1\,mM buffer; the shaded band covers sweat (10--100\,mM). Computed for $\epsperp = 7$; values for $\epsperp = 10.6$ are about 30\% lower.}
\label{fig:charge}
\end{figure}

We consider a WSe$_2$/WS$_2$ heterobilayer with WS$_2$ facing the analyte, a 2\nm\ ion-free receptor layer, and a bound charge of $10^{12}\,e/\mathrm{cm}^2$, about one elementary charge per $10\times10\nm^2$. Measured dry, the PL peak shifts by 11--16\meV\ (Table~\ref{tab:charge}, Fig.~\ref{fig:charge}). In electrolyte the shift collapses. In phosphate-buffered saline (PBS, $\lambda_D = 0.78\nm$) it is 0.03--0.05\meV\ with a 10\nm\ hBN gate and 0.002\meV\ with a 285\nm\ SiO$_2$ gate. Sweat, with ionic strength 10--100\,mM, gives at most 0.18\meV.

The physics is a capacitive divider. The field lines of the bound charge end either on the counter-ions in the electrolyte or on the gate. The fraction reaching the gate, and hence crossing the bilayer, is the gate capacitance divided by the sum of gate and double-layer capacitances. In PBS the surface potential is about 1.5\,mV, the scale that FET biosensors detect, but only about 0.05\,mV of it drops across the bilayer. Without a back gate the bilayer floats and no field crosses it at all, so the shift is zero to numerical precision, whatever the ionic strength. A thin back gate is therefore essential.

\begin{table}[t]
\caption{Charge-route PL shift for $10^{12}\,e/\mathrm{cm}^2$ on a 2\nm\ receptor layer. Ranges span $\epsperp = 10.6$ to 7. The 0.1\,mM value exceeds the range of linear Debye--H\"uckel theory and is an upper bound.}
\label{tab:charge}
\begin{tabular}{lccc}
\toprule
Condition & $\lambda_D$ & 10\nm\ hBN gate & 285\nm\ SiO$_2$ gate \\
\midrule
Dry & -- & 11--16\meV & 11--16\meV \\
0.1\,mM & 30\nm & 1.1--1.6\meV & 0.06--0.09\meV \\
1\,mM & 9.6\nm & 0.37--0.55\meV & 0.02--0.03\meV \\
10--100\,mM & 1--3\nm & 0.04--0.18\meV & 0.002--0.009\meV \\
PBS (150\,mM) & 0.78\nm & 0.03--0.05\meV & 0.002\meV \\
No back gate & any & 0 & 0 \\
\bottomrule
\end{tabular}
\end{table}

\begin{figure}[t]
\centering
\includegraphics[width=8.39cm]{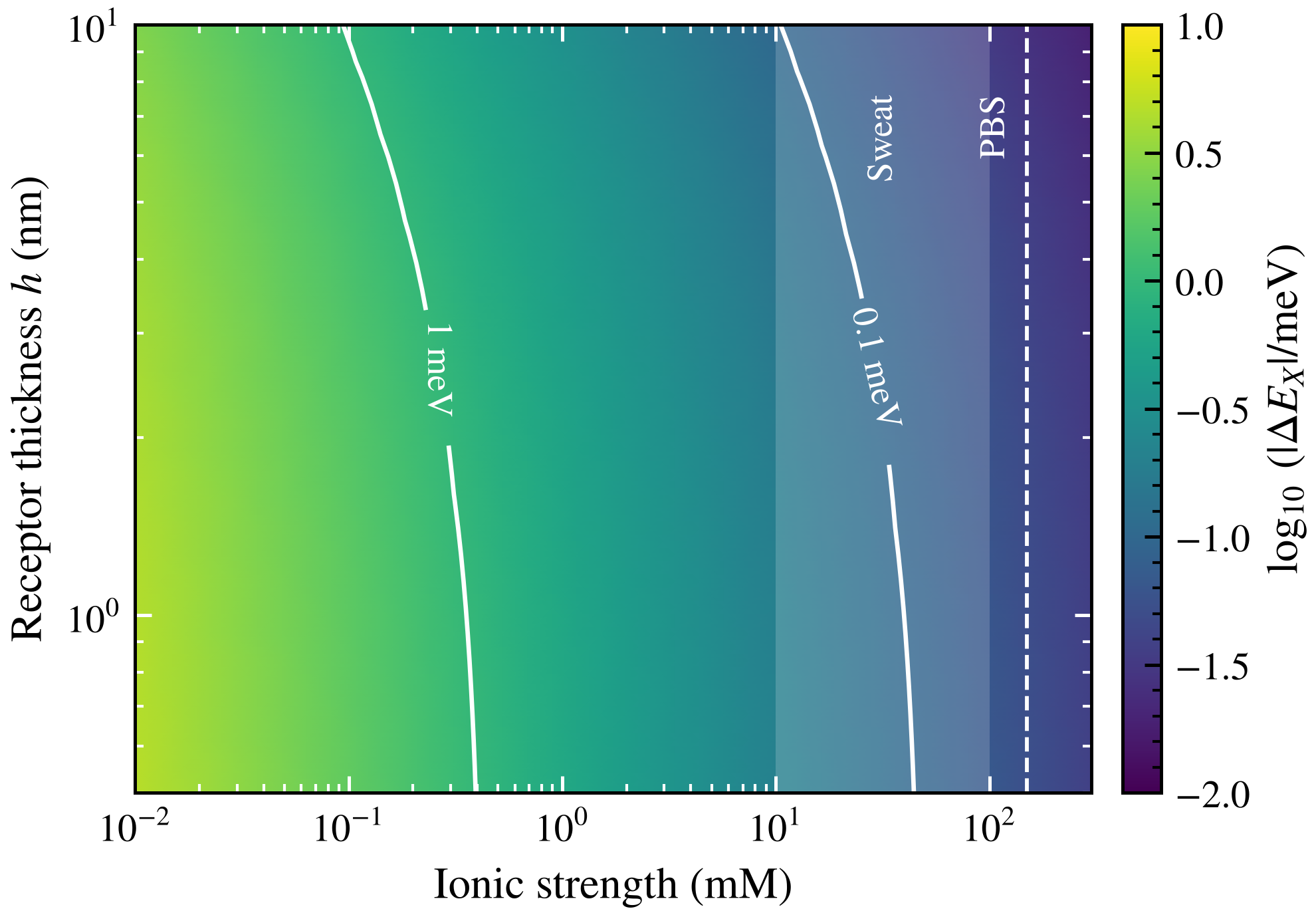}
\caption{Design map for ensemble readout. Magnitude of the PL shift for $10^{12}\,e/\mathrm{cm}^2$ as a function of ionic strength and receptor-layer thickness, with a 10\nm\ hBN back gate and $\epsperp = 7$. White contours mark 0.1 and 1\meV. The lighter band covers sweat (10--100\,mM) and the dashed line marks PBS. Values at low ionic strength are upper bounds (linear Debye--H\"uckel theory).}
\label{fig:map}
\end{figure}

Figure~\ref{fig:map} maps the ensemble charge-route signal against ionic strength and receptor thickness. The 1\meV\ contour lies below 0.5\,mM for all receptor thicknesses. Physiological fluids lie two orders of magnitude in ionic strength beyond it.

\subsection{Dielectric route}

\begin{figure}[t]
\centering
\includegraphics[width=14.63cm]{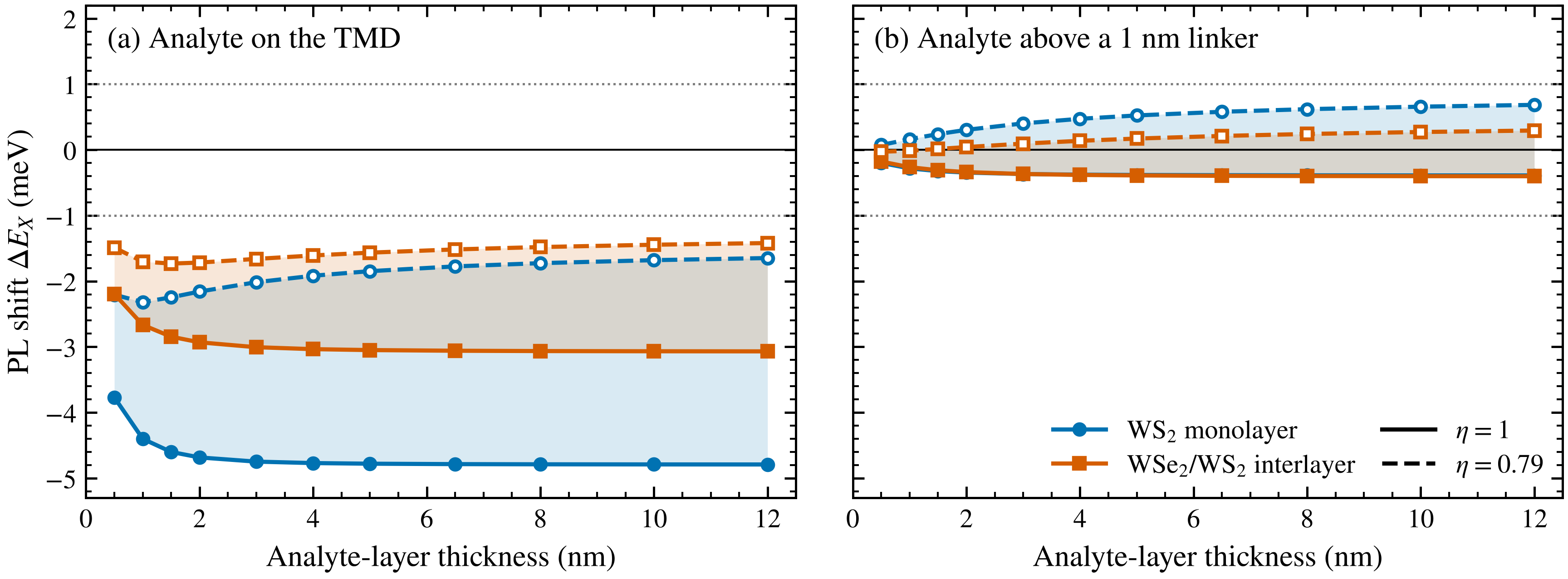}
\caption{Dielectric route. PL shift of the WS$_2$ monolayer exciton (circles) and of the WSe$_2$/WS$_2$ interlayer exciton (squares) when a dense analyte layer (optical permittivity 2.1) replaces water (1.78) on an hBN-supported device, as a function of the analyte-layer thickness, with (a)~the analyte directly on the TMD and (b)~the analyte above a 1\nm\ linker. Solid lines with filled symbols use the raw gap model ($\eta=1$); dashed lines with open symbols use the calibrated model ($\eta = 0.79$). Shading marks the range between the two. Dotted lines mark $\pm1\meV$.}
\label{fig:dielectric}
\end{figure}

When a dense analyte layer replaces water next to the TMD, the optical permittivity of the top environment rises from 1.78 to about 2.1. This reduces both the exciton binding energy and the band gap. Directly on the TMD, the PL shift is $-1.7$ to $-4.8\meV$ for a WS$_2$ monolayer and $-1.4$ to $-3.1\meV$ for the WSe$_2$/WS$_2$ interlayer exciton (Fig.~\ref{fig:dielectric}); the ranges span the calibrated and raw gap models. The shift saturates once the analyte layer is about 2\nm\ thick.

Behind a 1\nm\ linker the shift drops below 1\meV\ in magnitude, to $-0.4$ to $+0.7\meV$ for the monolayer and $-0.4$ to $+0.3\meV$ for the interlayer exciton. Even its sign is then uncertain. The image-charge gap shift is short-ranged and falls off within about 1\nm, so a linker leaves mostly the binding-energy change, which nearly cancels it. Mobile ions do not affect this route, because excitons respond at optical frequencies. The values assume full coverage and scale down with partial coverage. In this geometry the interlayer exciton shifts less than the WS$_2$ monolayer exciton, so the interlayer configuration offers no advantage for the dielectric route. Classical optical sensors meet the same limitation, because biological matter differs little in permittivity from the surrounding liquid, so that the scattered signal of a bioinclusion is only a small fraction of the guided field~\cite{valagiannopoulos2025}.

\subsection{Discrete charges and line broadening}

\begin{figure}[t]
\centering
\includegraphics[width=7.92cm]{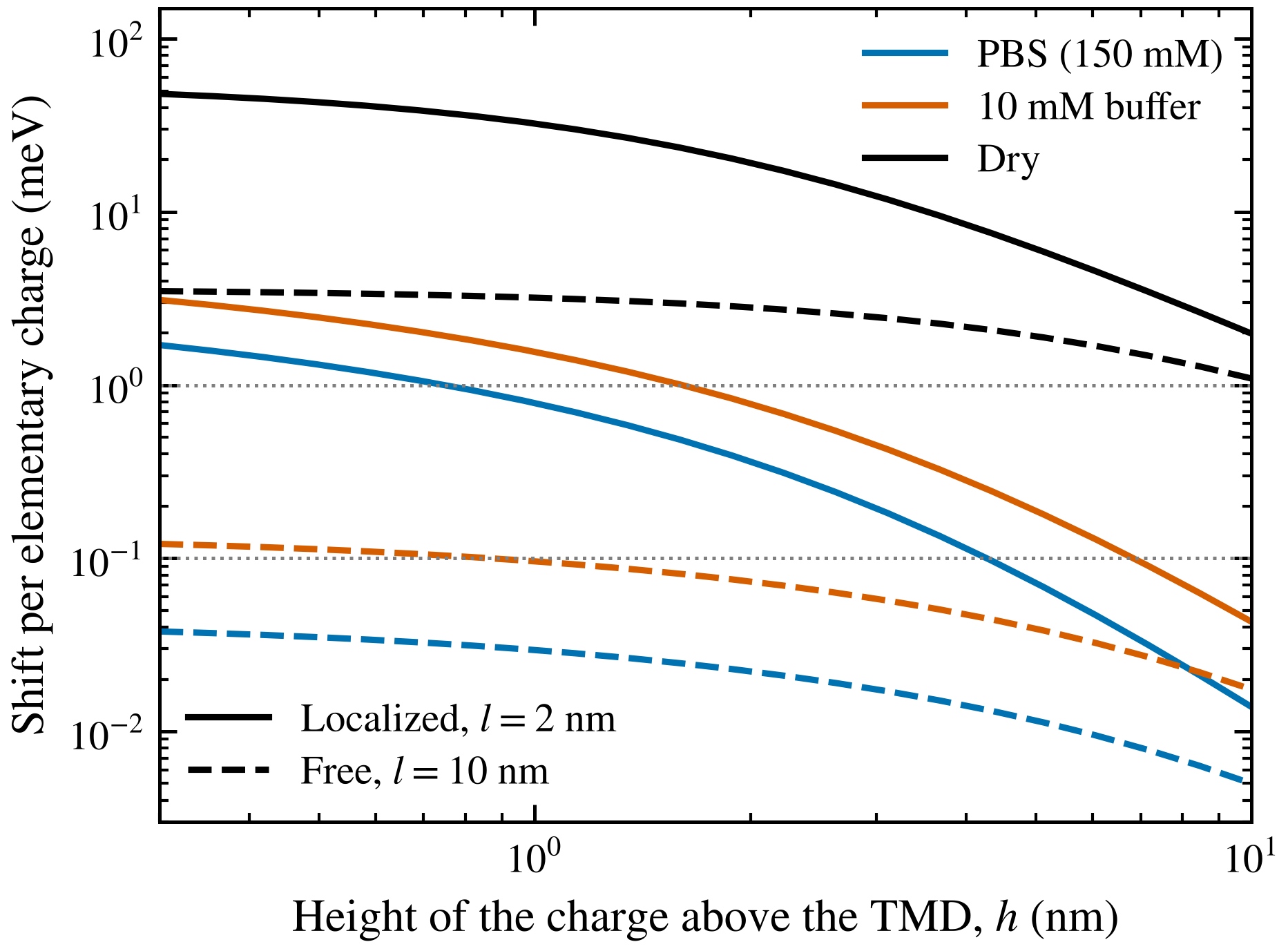}
\caption{Shift of an interlayer exciton caused by one elementary charge directly above it, as a function of the height of the charge above the TMD surface, in PBS, in a 10\,mM buffer and dry. Solid lines are for a localized exciton ($l = 2\nm$) and dashed lines for a free exciton ($l = 10\nm$). Dotted lines mark 1\meV\ and 0.1\meV, the latter being the typical linewidth of a trapped exciton at cryogenic temperature. Computed for $\epsperp = 7$ with a 10\nm\ hBN back gate.}
\label{fig:discrete}
\end{figure}

A uniform charge sheet averages away the local field of each molecule. Treating molecules as point charges [Eqs.~(\ref{eq:mean})--(\ref{eq:single})] reproduces the sheet result for the mean shift to $2\times10^{-4}$ and adds two quantities. The random local fields broaden the ensemble line. For $10^{12}$ molecules/cm$^2$ in PBS the broadening is 0.09--0.13\meV\ for localized excitons ($l = 2\nm$), larger than the mean shift but still well below 1\meV. The shift of a single exciton from one charge directly above it is larger still, 0.26--0.36\meV\ in PBS at a height of 2\nm\ and 14--19\meV\ dry (Fig.~\ref{fig:discrete}). The single-charge response of a localized exciton is therefore the most sensitive quantity available. This motivates the single-emitter regime below.

\section{Single trapped excitons as single-molecule probes}
\label{sec:single}

Moir\'e-trapped interlayer excitons are localized, emit single photons~\cite{baek2020}, and show linewidths of 26--100\,$\mu$eV at 4\,K under 17--200\nm\ of hBN~\cite{baek2020,li2022}. Their homogeneous linewidth rises from about 0.25 to 0.6\meV\ between 4 and 12\,K~\cite{wang2023}, and above about 100\,K the excitons leave the traps~\cite{blundo2023}. Single trapped excitons have already been used to detect individual electrons inside a device~\cite{baek2021,li2022}. We now ask whether they can detect individual molecules bound on the surface. This regime is necessarily cryogenic, so we consider dry samples.

\begin{figure}[t]
\centering
\includegraphics[width=7.75cm]{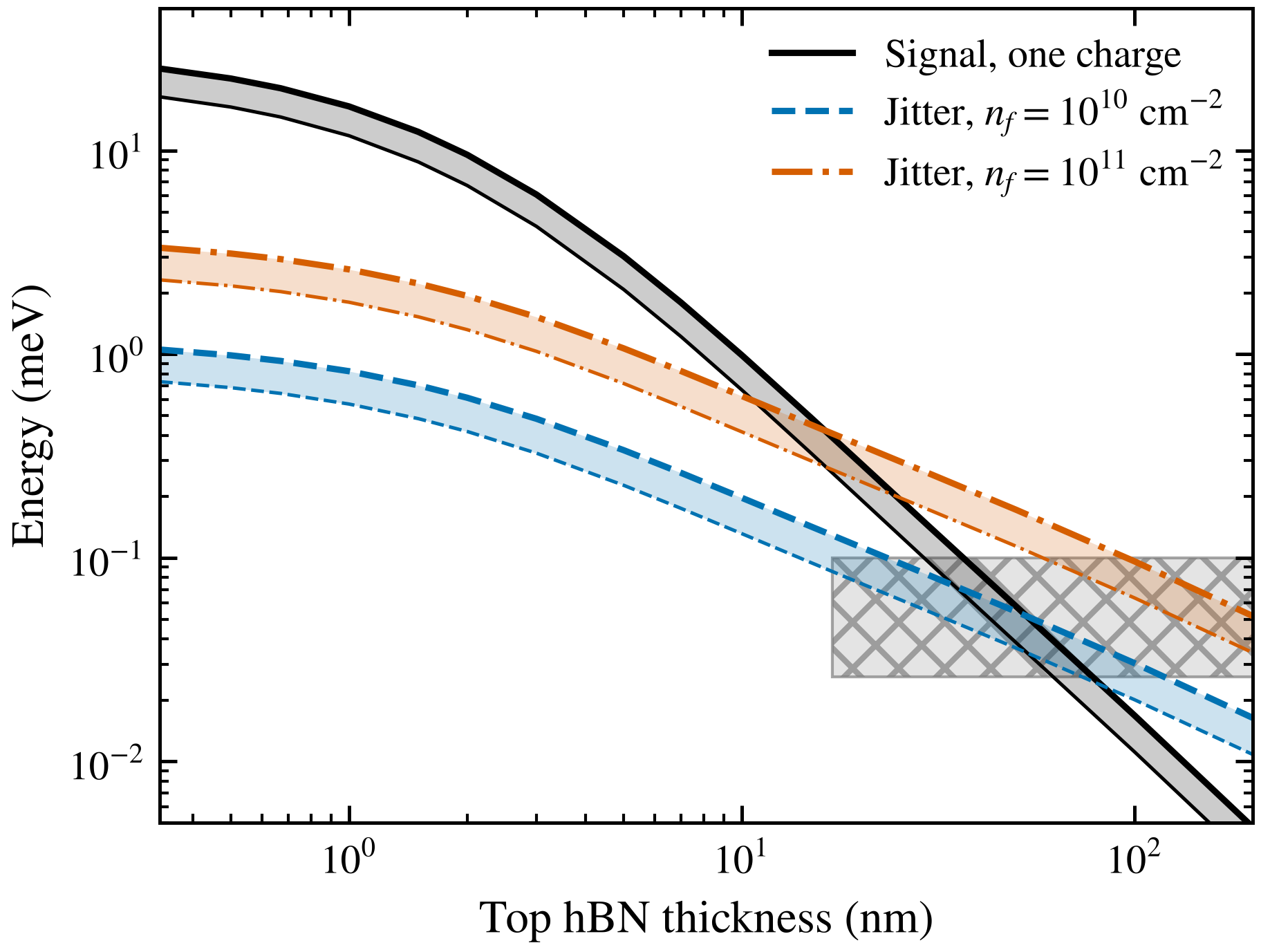}
\caption{Single trapped interlayer exciton (MoSe$_2$/WSe$_2$, $l = 2\nm$), dry, at 4\,K, with a 1\nm\ receptor on top of an hBN layer of variable thickness. The black curve is the shift from one elementary charge directly above the emitter. The blue and orange curves show the spectral jitter from fluctuating surface charges of density $n_f = 10^{10}$ and $10^{11}\,\mathrm{cm}^{-2}$. Thick lines are for $\epsperp = 7$, thin lines for $\epsperp = 10.6$, with the band between them shaded. The hatched box marks measured linewidths (26--100\,$\mu$eV) of trapped emitters under 17--200\nm\ of hBN~\cite{baek2020,li2022}.}
\label{fig:trapped}
\end{figure}

We model a MoSe$_2$/WSe$_2$ trapped exciton of extent $l = 2\nm$ beneath top hBN of thickness $t$, with a 1\nm\ receptor on top and a gated 20\nm\ bottom hBN. One elementary charge directly above shifts the emitter by 12--16\meV\ for $t = 1\nm$, 7--10\meV\ for $t = 2\nm$, and 0.2--0.3\meV\ for $t = 20\nm$ (Fig.~\ref{fig:trapped}, Table~\ref{tab:trapped}). The emitter responds to charges within a radius of about 7\nm.

The noise is set by spectral jitter, not by photon counting. With a 0.1\meV\ linewidth and $10^4$ detected photons, a Lorentzian line centre is located to $\Gamma/\sqrt{2N} \approx 0.7\,\mu$eV. Jitter arises from charges near the surface that switch at random. Modelling them as independent charges of density $n_f$ in the receptor plane, Eq.~(\ref{eq:var}) gives the jitter, and the single-molecule signal-to-jitter ratio becomes
\begin{equation}
\mathrm{SNR} = \frac{1}{\sqrt{n_f\,A_\mathrm{eff}}}, \qquad A_\mathrm{eff} = \frac{\int f(r)^2\,d^2r}{f(0)^2},
\label{eq:snr}
\end{equation}
where $A_\mathrm{eff}$ is the capture area of the emitter. The ratio is nearly independent of $\epsperp$ and $l$, because both signal and jitter scale with the same kernel. For 1--2\nm\ of hBN, $A_\mathrm{eff} = 25$--40\nm$^2$ and the SNR is 16--20 for $n_f = 10^{10}\,\mathrm{cm}^{-2}$ and 5--6 for $10^{11}\,\mathrm{cm}^{-2}$. Thin hBN raises the signal faster than the jitter, so thinner is better.

\begin{table}[t]
\caption{Single trapped emitter, dry, 1\nm\ receptor. Signal from one elementary charge directly above; jitter for fluctuating-charge densities $n_f = 10^{10}$ / $10^{11}\,\mathrm{cm}^{-2}$. Ranges span $\epsperp = 10.6$ to 7.}
\label{tab:trapped}
\begin{tabular}{lccc}
\toprule
Top hBN & Signal & Jitter & SNR \\
\midrule
1\nm  & 12--16\meV & 0.6--0.8 / 1.8--2.6\meV & 20 / 6 \\
2\nm  & 7--10\meV & 0.4--0.6 / 1.3--1.9\meV & 16 / 5 \\
5\nm  & 2--3\meV & 0.2--0.3 / 0.7--1.1\meV & 9 / 3 \\
20\nm & 0.2--0.3\meV & 0.08--0.11 / 0.24--0.36\meV & 3 / 0.8 \\
\bottomrule
\end{tabular}
\end{table}

The density $n_f$ is not known for a functionalized surface and is the main uncertainty of this section. One consistency check is available. Under about 20\nm\ of hBN, $n_f = 10^{10}\,\mathrm{cm}^{-2}$ gives a jitter of 0.08--0.11\meV, matching the measured linewidths~\cite{baek2020}. Spectral wandering is reported under 17\nm\ of hBN~\cite{baek2020} but not under 200\nm, where the hBN was chosen to suppress charge fluctuations~\cite{li2022}. Both observations agree with Eq.~(\ref{eq:snr}), though they do not determine $n_f$.

Binding events would appear as discrete, reproducible spectral jumps of individual emitters. Because each emitter samples only its capture area, the fraction of emitters that jump measures the surface density $n$ of bound molecules through $p = 1 - \exp(-\pi r^2 n)$ with $r \approx 7\nm$, giving 1.5\% at $10^{10}$ and 14\% at $10^{11}$ molecules/cm$^2$. This suggests a digital counting readout over arrays of isolated emitters, for example in nanofabricated pillars~\cite{wang2023} or in the periodic trap arrays formed by the moir\'e potential itself~\cite{yu2017}.

\section{Discussion}
\label{sec:discussion}

The results divide interlayer-exciton sensing into three regimes.

\emph{Ensemble readout in physiological fluid} is not viable by PL peak shift. Both routes give shifts of order $10^{-2}$ to $10^{-1}\meV$, one to two orders of magnitude below the ensemble interlayer linewidths of several meV reported even at 4\,K~\cite{baek2021}. Line broadening from discrete charges does not rescue it, and dielectric disorder adds further inhomogeneous broadening~\cite{raja2019}.

\emph{Ensemble readout after washing and drying, or in dilute buffer,} is viable with a gated device, giving 11--16\meV\ dry and about 0.4--0.6\meV\ at 1\,mM with a thin hBN gate. This favours charged analytes. A small neutral molecule such as cortisol gives no direct charge signal unless the receptor itself moves charge on binding, as in aptamer-based FET sensors~\cite{nakatsuka2018}, whereas a large charged protein such as C-reactive protein suits the charge route. Permeable polymer layers, which enlarge the effective screening length at FET surfaces~\cite{gao2015}, may play a similar role here. Every variant needs a back gate, including flexible or wearable designs.

\emph{Single-emitter readout} at cryogenic temperature can detect individual bound molecules, with signals of 7--16\meV\ per charge against 0.4--2.6\meV\ of predicted jitter under 1--2\nm\ of hBN. It is a laboratory technique for counting molecules, not a wearable sensor, and its key unknown, the density of fluctuating surface charges, can be measured directly from the linewidth of emitters under thin hBN before any analyte is added.

The model has limitations. The gap renormalization is static and needs one empirical factor. Carriers are fixed at the layer mid-planes, and the moir\'e potential enters only through the trap extent $l$. The electrolyte is treated in linear Debye--H\"uckel theory without a Stern layer or charge regulation, which makes the low-ionic-strength values upper bounds. The single-electron benchmark involves a trapped trion, whereas we model a neutral exciton. Free-standing heterobilayers, in which interlayer-exciton interactions are markedly enhanced~\cite{sun2022}, would provide a direct test of the predicted environment dependence of interlayer excitons. None of these affects the order-of-magnitude conclusions, because physiological ensemble shifts lie 20--500 times below a 1\meV\ threshold, more than any single uncertainty.

\section{Conclusion}
\label{sec:conclusion}

We have quantified the limits of label-free optical biosensing with interlayer excitons using a model benchmarked against published measurements of exciton binding, environment shifts, Stark slopes and single-electron response. In physiological buffer, both the Stark and the dielectric routes give ensemble PL shifts far below 1\meV; ionic screening, the floating-device limit and the cancellation of gap and binding-energy changes are the reasons. Dry or dilute readout with a thin back gate recovers meV-scale signals. Single moir\'e-trapped excitons under thin hBN respond to individual bound charges with shifts of 7--16\meV, above the predicted jitter, and offer a route to single-molecule counting. The design rules derived here, in particular $\mathrm{SNR} = 1/\sqrt{n_f A_\mathrm{eff}}$, identify which experiments are worth doing.

\section*{Data availability statement}
The data and code that support the findings of this study are available from the corresponding authors upon reasonable request.

\appendix
\section{Numerical checks}
\label{app:checks}

Table~\ref{tab:checks} lists the numerical checks of the solver and of the sensing electrostatics. The validation script that runs them is available from the corresponding authors upon reasonable request.

\begin{table}[ht]
\caption{Numerical checks of the solver and the sensing electrostatics. Deviations are relative unless given as an energy.}
\label{tab:checks}
\begin{tabular}{lc}
\toprule
Check & Deviation \\
\midrule
2D hydrogen vs exact solution & $6\times10^{-5}$ \\
Monolayers vs diffusion Monte Carlo$^{\rm a}$ & 2.6--4.4\meV \\
Real-space vs $q$-space solver & $\le 0.001\meV$ \\
Interlayer $\to$ monolayer as $d\to 0$ & 1.7\meV$^{\rm b}$ \\
Grid convergence & $<10^{-4}\meV$ \\
Gap-shift integral vs analytic result & $<0.002\meV$ \\
Electrostatics vs image-charge series & $4\times10^{-15}$ \\
Slab model $\to$ Keldysh model as $t\to 0$ & 0.01\meV \\
Dry gated device vs capacitor result & $1\times10^{-6}$ \\
Electrolyte vs analytic Debye--H\"uckel & $2\times10^{-4}$ \\
Field across a floating bilayer & 0$^{\rm c}$ \\
Green's function vs uniform medium & $4\times10^{-16}$ \\
Discrete charges vs uniform sheet & $2\times10^{-4}$ \\
Emitter profile, real vs $q$ space & $1\times10^{-4}$ \\
\bottomrule
\end{tabular}
\par\smallskip\begin{minipage}{0.62\textwidth}\footnotesize
$^{\rm a}$ Expected offset, since the DMC calculation~\cite{mayers2015} used a slightly modified potential.\\
$^{\rm b}$ At $d = 0.0025\nm$; the approach to the limit is monotonic.\\
$^{\rm c}$ To numerical precision ($10^{-15}$\,eV).
\end{minipage}
\end{table}


\end{document}